\documentclass[aps,prd,reprint,preprintnumbers,nofootinbib,superscriptaddress,floatfix,longbibliography]{revtex4-2}

\usepackage{amsmath,amssymb}
\usepackage{graphicx}
\usepackage{hyperref}
\hypersetup{hidelinks}

\newcommand{\AutoPhysicist}{AutoPhysicist-T}
\begin{document}
\preprint{BARI-TH/792-26}
\raggedbottom

\title{AutoPhysicist-T: An Evidence-Guided Agentic Workflow for Theoretical Physics}

\author{Xun Chen}
\email{chenxun@usc.edu.cn}
\affiliation{School of Nuclear Science and Technology, University of South China, Hengyang 421001, China}
\affiliation{INFN --- Istituto Nazionale di Fisica Nucleare --- Sezione di Bari, Via Orabona 4, 70125 Bari, Italy}

\author{Stefano Nicotri}
\email{nicotri@infn.it}
\affiliation{INFN --- Istituto Nazionale di Fisica Nucleare --- Sezione di Bari, Via Orabona 4, 70125 Bari, Italy}

\date{\today}

\begin{abstract}
We present \AutoPhysicist{}, a large language model (LLM)-based workflow for theoretical physics designed to make the evidence behind each claim traceable from the research question to the manuscript.
Starting from a paper or an arXiv identifier, it proceeds through 25 stages in five phases: source, idea, data and derivation, program and evidence, and manuscript.
Once a question is chosen, a Research Contract records the question, its assumptions, and the evidence needed to assess the proposed contribution.
Before drafting, Evidence Synthesis compares the results obtained with these requirements.
This comparison informs the scope of the manuscript, and a Final Report lists the checks that remain open.
The application records which materials each request supplied, which passages were retrieved, which programs ran and what they produced, and the files delivered at each stage.
It runs locally, calls OpenAI-compatible model APIs, and executes calculations in Python.
Three runs based on two papers in holographic QCD completed all 25 stages.
Given only a paper, each run chose its own research question.
The runs obtained analytical and numerical values of a baryon-number susceptibility ratio agreeing to within \(4\times10^{-9}\), a quasinormal-mode frequency that differs from a published value but was later reproduced by two independent methods, and a lattice-gas example in which additive fits matching three low-order charge cumulants and the critical point underestimate the critical amplitude by over \(42\%\).
Their records show a claim narrowed when a decisive check was missing, a failed benchmark that prevented the planned dynamical calculations, and model-assisted reviews that caught one overstatement but missed an incorrect inference.
The source code is publicly available.
\end{abstract}

\maketitle

\section{Introduction}

Large language models (LLMs) can assist with several parts of the scientific workflow, including summarizing papers, searching the
literature, proposing research directions, writing code, running calculations, and drafting text. In theoretical physics, the resulting
manuscript must clearly indicate which assumptions, derivations, numerical
checks, data, and prior results support its conclusions. This becomes especially important when AI assists with both the research and the writing of the manuscript.

The broader ambition of using AI for scientific discovery is reflected in the Nobel Turing Challenge~\cite{nobel-turing} and in OpenAI's stated goal of developing an automated AI researcher~\cite{openai_autoresearcher}. Huang et al.\ discuss how AI agents could formulate hypotheses, understand their domain of applicability, express them in measurable terms, and design tests for these hypotheses, with attention to human--AI collaboration and reproducibility~\cite{agentic-ai-science}. Existing systems support different parts of this process. The AI Scientist and AI Scientist-v2 systems connect idea generation, experiment execution, writing, and review in machine learning research~\cite{ai-scientist,ai-scientist-v2}. Agent Laboratory starts from a research idea supplied by a human and proceeds through literature review, experimentation, and reporting~\cite{agent-lab}.
AutoResearchClaw combines multi-agent debate and
iterative experimentation with human input and uses lessons from
earlier runs to guide later research~\cite{liu2026autoresearchclaw}.
SciAgents uses multiple agents to reason over a graph of scientific concepts~\cite{sciagents}. The Qiushi Discovery Engine uses agents to conduct experiments on a physical optical platform~\cite{qiushi}, while the AI co-scientist generates and refines hypotheses for research goals specified by scientists~\cite{ai-coscientist}. In theoretical physics, a central question is how to preserve the link between the claims in a manuscript and the assumptions, derivations, and calculations that support them.

In physics, PhysMaster combines analytical reasoning with code-based
computation for theoretical and computational research~\cite{physmaster}.
Solver Agent records assumptions, derivations, and computations in
a persistent ledger and uses separate agents to check intermediate
steps and final results in theoretical-physics calculations and
proofs~\cite{solver-agent}.
Multi-agent systems have also been used for cosmological data analysis
and parameter estimation~\cite{cmbagent-cosmo,cmbagent}. Denario
connects idea generation, literature checking, computation, and
manuscript preparation in a modular workflow~\cite{denario}. Surveys
of scientific agents and LLM planning discuss the broader range of
architectures and evaluation methods~\cite{scientific-agents-survey,llm-agent-planning-survey}.

In lattice and quantum-simulation studies of field theories, Jianmu-Q maps field-theory models
to quantum circuits, and LQCDMaster generates executable lattice-QCD
measurement workflows~\cite{wang2026jianmuq,gao2026lqcdmaster}.
In flavor physics, flavorSU(3) and CRAFTS construct heavy-hadron decay
amplitudes using flavor symmetry~\cite{zhang2026flavorsu3,geng2026crafts}.
FeynFacet derives analytic next-to-leading-order QCD hard functions
for transverse spin transfer, and agent-guided searches have produced
new bases for two-loop Feynman integrals~\cite{kang2026feynfacet,petitrosas2026integralbases}.
In cosmological phase-transition studies, PTagent constructs
finite-temperature potentials from reviewed model specifications, and
DarkAgents fits gravitational-wave spectra while recording assumptions
and priors~\cite{wu2026ptagent,lucente2026darkagents}.

Applications in nuclear and particle physics include detector
optimization, collider phenomenology, and accelerator
control~\cite{Hill2026,Qiu2026,Hellert2026}.
CoLLM supports event-selection code generation and
subsequent deep-learning analysis, and llm4smeft uses summaries of
existing fits to suggest candidate effective operators for specified
observables~\cite{esmail2026collm,hammad2026smeft}.
When published
measurements or standardized benchmarks are available, they provide
reference points for assessing the outputs of these
workflows~\cite{Diefenbacher2025}. Proof-of-concept studies, for
example, have used agents to analyze publicly available collider data for Higgs
boson measurements in the diphoton and tau-pair
channels~\cite{GendreauDistler2025,Moreno2026_184}. The resulting
measurements can be compared with published values. An exclusion
limit can likewise be recomputed when the data, signal and background
models, and statistical procedure are specified.
Collider-Bench compares agents' predictions with
published signal-region yields from Large Hadron Collider searches
and uses an LLM to check whether the predictions can be traced
to simulations the agents ran~\cite{faroughy2026colliderbench}.
For a recent
review of machine learning in high-energy nuclear physics, see
Ref.~\cite{Chen:2026mtw}.

A related line of work examines how language models use tools,
coordinate multi-step tasks, and respond to feedback. ReAct
interleaves reasoning with external actions~\cite{react}, while
Toolformer explores how models learn to call tools~\cite{toolformer}.
AutoGen and MetaGPT provide frameworks for coordinating agents and
structuring tasks~\cite{autogen,metagpt}. Tree of Thoughts and
Reflexion explore how search and feedback can guide
problem-solving~\cite{tree-of-thoughts,reflexion}. In scientific
applications, ChemCrow and Coscientist use external tools for
chemistry tasks~\cite{chem-crow,coscientist}. The appropriate checks
depend on the task. Statements in source-grounded writing can be
checked against retrieved materials~\cite{storm}, while execution
provides a way to evaluate candidate solutions in software engineering
and program search~\cite{swe-bench,funsearch}. When a mathematical
statement and its proof can be formalized, a suitable verifier can
check the proof~\cite{theorem-proving}. In a research workflow,
retaining source materials and execution records helps readers trace
how the results reported in a manuscript were obtained and checked.

\begin{figure*}[t]
\centering
\includegraphics[width=\textwidth]{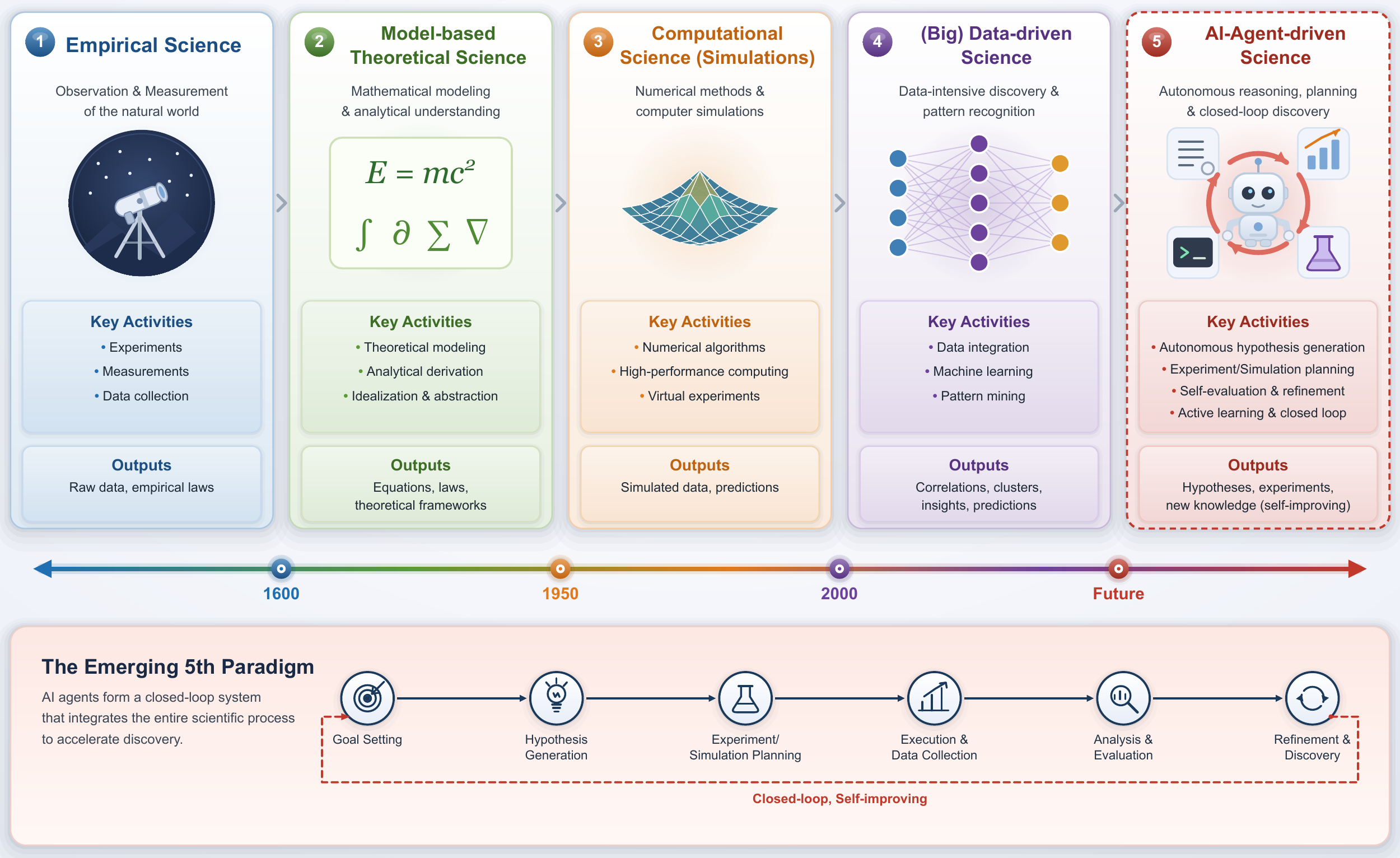}
\caption{Agent-assisted research in the context of four complementary
modes of scientific practice: empirical observation, model-based
theory, computational simulation, and data-intensive discovery.
The timeline marks the approximate period in which each mode became
prominent; earlier modes remain in use.
The lower panel sketches a possible research cycle. The dashed arrow
represents feedback from refinement to goal setting; this closed loop
is a goal for future development.
Figure~\ref{fig:workflow} shows the stages implemented in
\AutoPhysicist{}.}
\label{fig:paradigms}
\end{figure*}

Following Jim Gray's discussion of eScience and of \emph{The Fourth
Paradigm: Data-Intensive Scientific Discovery}, we view empirical
observation, analytical modeling, computational simulation, and
data-intensive discovery as complementary modes of scientific
practice~\cite{gray-escience,fourth-paradigm}. The term ``fifth
paradigm'' has been used in discussions of AI for science to refer to
both machine-learning emulators trained on simulation data and
broader proposals for agent-assisted
research~\cite{bishop-fifth-paradigm,cacm-fifth-paradigm,agent4s}.
Figure~\ref{fig:paradigms} illustrates a possible agent-assisted
research cycle, from goal setting and hypothesis generation to
execution, evaluation, and refinement. The feedback arrow shows
how refinement can inform the next round of goal setting.

In theoretical physics, different kinds of claims require different checks. An analytical result may hold only under a particular approximation or within a specified domain. A numerical result may require checks of stability and accuracy, as well as verification of the provenance of its inputs. A claim of novelty requires comparison with relevant prior work to identify what is new in the result, the method, or its range of applicability. Fluent exposition can obscure which checks were performed, what they establish, and which questions remain open~\cite{illusions}.
In the \emph{Into the Unknown} benchmark, 114 of 135
submissions failed an integrity check. Common problems included
discrepancies between manuscripts and code, numerical claims
inconsistent with the records, and reports of work that had not
been performed~\cite{kim2026unknown}.
PaperBench evaluates research reproduction, while TPBench focuses on problem solving in theoretical physics~\cite{paperbench,tpbench}. PhysClosureBench assesses both progress on individual research steps and the sufficiency of the evidence obtained to answer the stated physics question within its applicable scope~\cite{physclosurebench}. Kosmos illustrates a related approach to traceability by linking statements in its reports to analysis code or primary literature~\cite{kosmos}.
Xcientist uses evidence graphs and validation contracts to
audit discrepancies between claims and their sources, code, or
experiments~\cite{wang2026xcientist}.
For a workflow that produces a manuscript, a practical question is how to link each retained claim to its supporting sources, derivations, or computations, and to document the checks that remain incomplete or inconclusive.

\AutoPhysicist{} is a prototype workflow for LLM-assisted research
in theoretical physics. Its purpose is to make a research attempt
traceable from the source materials through to the conclusions reported in
a manuscript. A user can start with a \TeX{} source package, a PDF,
or an arXiv identifier. The workflow examines the input materials
and related literature, then uses them to propose candidate research
directions and to compare those directions with prior work. Before
proceeding to detailed derivations or computations, it creates a
record called the Research Contract. This record states the research
question, its scope, the proposed contribution, the underlying
assumptions, and the evidence needed to assess that contribution.

The workflow proceeds through 25 stages covering research planning,
derivation, data acquisition and, where applicable, computation,
evidence synthesis, manuscript preparation, and review. It retains
source materials, intermediate results, and execution records for
use during synthesis and review. Before drafting, Evidence Synthesis
compares the results obtained with the evidence requirements recorded
in the Research Contract. It identifies which claims the available
evidence supports and records any checks that remain incomplete or
inconclusive. This assessment informs the scope and form of the
resulting document, which may be a paper draft, an exploratory
manuscript, or a research report. For a completed run, the Final
Report summarizes the deliverables, the evidence supporting the
retained claims, and the unresolved questions.

The application supports interactive stage-by-stage operation and
automatic progression within a budget. Selected technical failures can trigger bounded recovery, while an
unresolved interruption can pause a run with its records preserved.
Three runs based on two papers in holographic
QCD~\cite{Chen:2025goz,Chen:2026VectorMesons} illustrate how the
workflow selects questions and how the checks performed shape
the resulting manuscripts.

Sec.~\ref{sec:goals} presents the design goals and scope.
Sec.~\ref{sec:workflow} explains the staged workflow shown in
Fig.~\ref{fig:workflow}, and Sec.~\ref{sec:implementation} describes
the prototype implementation. Sec.~\ref{sec:evaluation} reports
on the three case studies. Sec.~\ref{sec:limitations} discusses
limitations and future evaluation, and Sec.~\ref{sec:conclusion}
summarizes the main conclusions.

\section{Design goals and scope}
\label{sec:goals}

The main goal of \AutoPhysicist{} is to make an LLM-assisted research
attempt traceable from the input source to the conclusions reported
in a manuscript. The workflow records the research question, the
evidence sought, the results obtained, and the checks that remain
open. It preserves source materials, intermediate artifacts, and
execution records so that a researcher can inspect the basis for
the reported conclusions. These records can show where a run stopped early or why the available evidence led to a narrower claim.

The workflow is intended for theoretical physics and phenomenology.
Depending on the research question, a run may involve literature
comparison, analytical derivation, data acquisition, numerical
computation, figure generation, and scientific writing. By default,
the workflow seeks a useful contribution and assesses it against
the closest applicable prior work identified in the literature
search. Reproduction and verification can provide a baseline for
this comparison or serve as the research objective when explicitly
requested. Manuscript Review examines whether the available evidence
supports the manuscript's argument and claims. Journal-Fit Review
considers the scope of the manuscript and the strength of its evidence
when assessing its suitability for submission. In API mode, the author model
performs these reviews by default. A separate reviewer model can
be configured through the backend. The scientific validity of the results
remains a matter for independent assessment.

Four design principles guide the workflow.

\emph{First, establish context before proposing a direction.}
The workflow resolves the input and prepares a source digest and a
literature survey before generating research directions. It then
compares the proposed directions with relevant prior work identified
in the search. The Research Contract records the research question,
its assumptions, and the evidence needed to assess the proposed
contribution.

\emph{Second, reconcile evidence before drafting.}
Evidence Synthesis compares the results actually obtained with the
evidence requirements in the Research Contract. It identifies which
conclusions are supported, the conditions under which they apply,
and the checks that remain incomplete or inconclusive. The
manuscript should reflect this scope.

\emph{Third, handle revisions and interruptions within bounds.}
The operator can redo the latest eligible stage while preserving its
earlier delivery. Selected technical failures are eligible for bounded
recovery. If operator intervention is needed, the run can pause with
its state and records preserved. When the evidence is insufficient,
the workflow can revise its approach or narrow its claims within the
agreed research goal and available budget. The reasons for any
revision are recorded.

\emph{Fourth, make the availability of evidence explicit.}
The request inventory records whether each item was supplied in full,
supplied in part, listed by path, or marked as unavailable. Read
records identify the passages returned by file reads. Together,
these records help a reviewer locate the material relevant to a
derivation, a program, or a reported numerical result.

A completed run produces a Final Report that summarizes the
deliverables, the evidence for the retained claims, and the remaining
questions, including those that bear on submission potential. The
application separately generates a factual summary of stage delivery
and technical interruptions. Depending on the evidence obtained, the
manuscript may take the form of a paper draft, an exploratory
manuscript, or a research report.

\section{Workflow architecture}
\label{sec:workflow}

\begin{figure*}[!t]
\centering
\includegraphics[width=\textwidth,height=0.74\textheight,keepaspectratio]
  {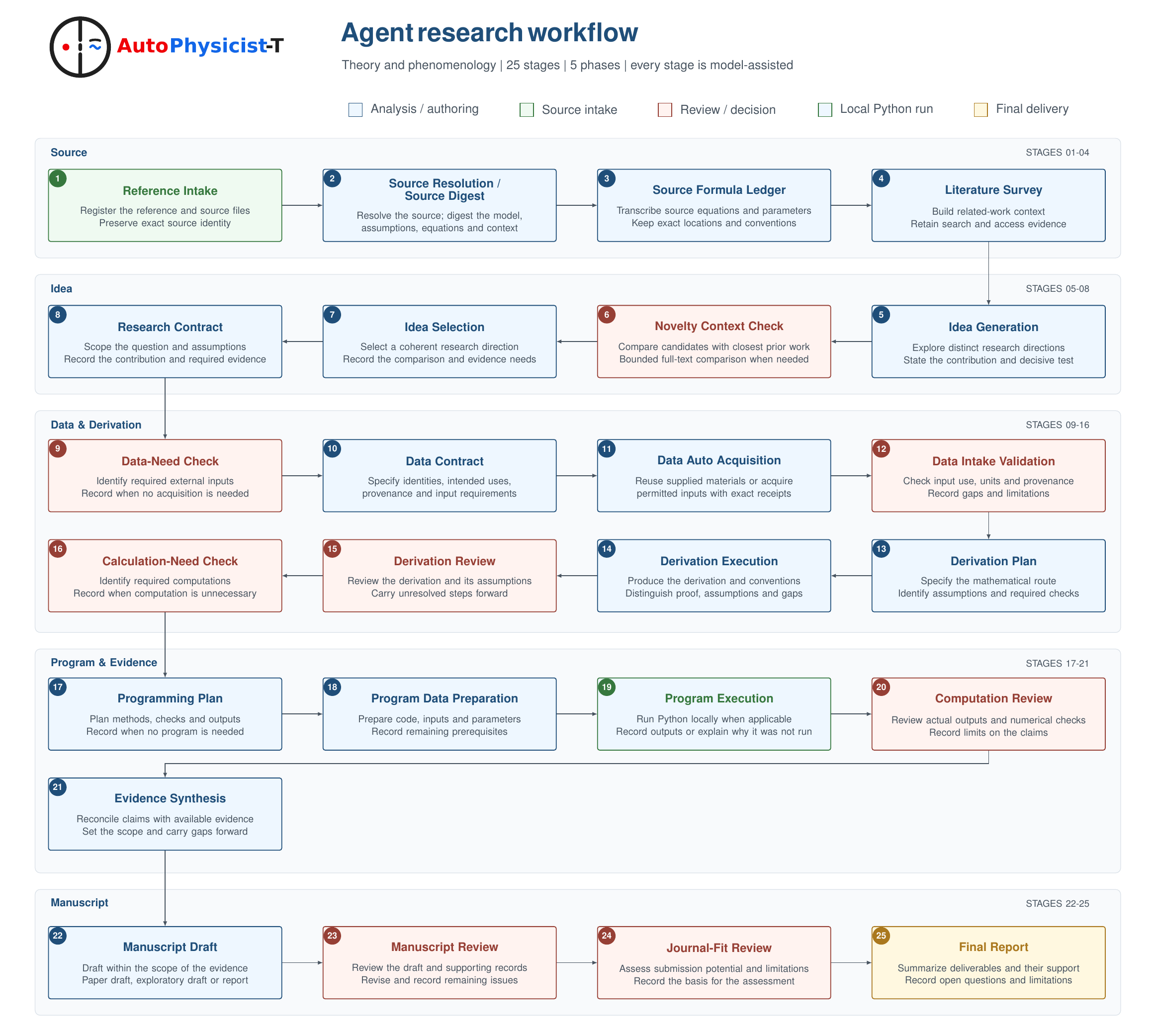}
\caption{The \AutoPhysicist{} workflow, with 25 stages in five phases.
Solid arrows indicate the order of stage deliveries. Every stage uses a model response; the colors indicate the role of each stage:
analysis or authoring, source intake, review or decision, local Python
execution, and final delivery. The relevant stages
record whether data acquisition, derivation, and computation are needed.
Evidence Synthesis informs the scope and form of the manuscript.}
\label{fig:workflow}
\end{figure*}

Figure~\ref{fig:workflow} shows the 25 stages of the current prototype,
organized into five phases: Source, Idea, Data and Derivation, Program
and Evidence, and Manuscript. Each stage has a place in the delivery
sequence, while the work it requires depends on the research question.
When external data, an additional derivation, or numerical computation
is unnecessary, the relevant stages record that decision and its reason.
Required work that remains unperformed is recorded as an open item.

The \emph{Source} phase builds context from the user's input, which may
be a \TeX{} source package, a PDF, or an arXiv identifier. Source
Resolution prepares a digest of the question addressed by the source,
its model, and its assumptions. The Source Formula Ledger records
equations, parameters, and conventions with their locations in the
source. Literature Survey assembles related results and references
for use in idea generation and comparison with prior work. The
literature tools search arXiv and INSPIRE-HEP, and a separate
acquisition tool can retrieve a named arXiv paper as a \TeX{} source
package or, when the source is unavailable, as a PDF.

The \emph{Idea} phase turns candidate directions into a scoped research
question. In version~\texttt{0.1.1}, we revised the
prompts for literature survey, idea generation, and candidate
assessment to encourage exploration beyond the source paper.
For open-ended tasks, the prompts ask the agent to identify a
physical question or mechanism that could be studied with a
different model, observable, or method. The prompts ask which
inputs to hold fixed and which observable, excluded from the
calibration, could distinguish competing explanations.
Novelty Context Check compares each proposal with the closest
applicable work examined. Idea Selection weighs the potential
scientific contribution against the cost of the smallest decisive
test. A more demanding proposal can take priority if it promises a
more informative result and has a feasible first step.
The Research Contract records the selected question,
its scope and assumptions, and the evidence needed to assess the
proposed contribution. The contract
can also specify a narrower approach within the agreed research goal
if key assumptions or inputs cannot be established.

The \emph{Data and Derivation} phase identifies any external inputs
needed for the proposed work, specifies their intended use, and
acquires or reuses available materials where applicable. Data Intake
Validation assesses the suitability and provenance of the inputs
and records any gaps. The derivation stages plan, carry out, and
review the analytical work where applicable, preserving the
assumptions and unresolved steps. Calculation-Need Check then
identifies which claims require numerical work.

The \emph{Program and Evidence} phase plans the calculations, prepares
the code and inputs, and runs Python locally where applicable.
Execution records document which calculations were run and which
outputs were produced. Computation Review examines the recorded
outputs and the numerical checks relevant to the claims. Evidence
Synthesis compares the results obtained with the evidence requirements
in the Research Contract. It identifies the supported claims, the
conditions under which they apply, and the checks that remain open.

The \emph{Manuscript} phase uses this assessment to prepare a paper
draft, an exploratory manuscript, or a research report. Manuscript
Review checks the draft against the available records, and Journal-Fit
Review assesses its submission potential and remaining limitations.
For a completed run, Final Report summarizes the deliverables, the
support for the retained claims, and the unresolved questions.
The operator can redo the latest eligible stage while preserving its
earlier delivery, or start a linked run that inherits completed
deliveries through an eligible saved stage boundary.

\section{Prototype implementation}
\label{sec:implementation}

\begin{table*}[!t]
\caption{Functions shown in Fig.~\ref{fig:workflow} and their
implementation status in the current prototype, followed by future
development goals. \emph{Implemented (bounded)} indicates an available
function whose use depends on the supported inputs, tools, or operating
limits.}
\label{tab:stages}
\begin{ruledtabular}
\begin{tabular}{p{0.23\textwidth}p{0.18\textwidth}p{0.51\textwidth}}
Function & Status & Notes \\
\colrule
Source Input &
Implemented &
Accepts uploaded source files or an arXiv identifier. \\
Source Resolution and Digest &
Implemented &
Resolves source materials and records their content and equations in
the source digest and Source Formula Ledger. \\
Literature Survey &
Implemented (bounded) &
Searches bibliographic records and abstracts from arXiv and INSPIRE-HEP. \\
Idea Generation &
Implemented &
Explores related questions across models, observables, or methods
and identifies a test for each proposed contribution. \\
Novelty Context Check &
Implemented (bounded) &
Compares proposed directions with relevant prior work using available
literature, including full text when acquired and examined. \\
Idea Selection &
Implemented &
Weighs the expected scientific contribution and the feasibility of
a decisive test, then records the reasons for the choice. \\
Research Contract &
Implemented &
Records the research question, assumptions, intended contribution,
scope, and required evidence. \\
Data Stages &
Implemented (bounded) &
Identify needed inputs, specify their intended use, acquire or reuse
available materials, and record their suitability and provenance. \\
Derivation Stages &
Implemented &
Plan, carry out, and review analytical derivations where applicable.
Record assumptions and unresolved steps. \\
Computation Stages &
Implemented (bounded) &
Plan calculations, execute Python locally when applicable, and review
recorded outputs. Record which planned calculations were not run and why. \\
Evidence Synthesis &
Implemented &
Relates claims to the results obtained and records remaining gaps and
the scope supported by the available evidence. \\
Manuscript Draft and Manuscript Review &
Implemented &
Prepare and review a paper draft, an exploratory manuscript, or a
research report within the scope supported by the available evidence. \\
Stage Revisions and Technical Recovery &
Implemented (bounded) &
Support additional work within stage limits, operator redo of the
latest eligible stage, and recovery for selected technical failures. \\
Journal-Fit Review &
Implemented &
Records a model-assisted assessment of submission potential and
identifies unresolved checks. \\
Manuscript Export and Final Report &
Implemented &
Prepares \LaTeX{} sources and provides a PDF when compilation succeeds.
Final Report summarizes the deliverables, evidence for retained claims,
and open issues. \\
\colrule
\multicolumn{3}{l}{\emph{Future development goals}} \\
Closed-Loop, Self-Improving Workflow &
Future work &
Use calculation results and review feedback to revise hypotheses and
research plans. Evaluate whether feedback from earlier runs improves
decisions in subsequent runs. \\
Multi-Agent Coordination &
Future work &
Assign distinct roles to agents for planning, derivation, computation,
and review, and record how they exchange and cross-check evidence. \\
Locally Hosted Models &
Future work &
Enable the full workflow to run with locally hosted models, including
tool use, manuscript drafting, and review. \\
\end{tabular}
\end{ruledtabular}
\end{table*}

The prototype runs as a local web application with a Node.js backend
that implements the stage sequence in Fig.~\ref{fig:workflow}. The
backend manages task files, source extraction, stage state, and
manuscript rendering. Research programs run through a locally
configured Python interpreter. The Windows x64 reference setup
specifies CPython 3.14.5 and a pinned set of Python dependencies.
The application uses locally installed XeLaTeX to compile manuscript
and stage PDFs, with BibTeX when a bibliography database is used. The prototype was developed through an iterative LLM-assisted coding process. We specified features in
natural language, used LLMs to generate and revise code, and tested
the resulting changes during development.

The public release supports research runs through
OpenAI-compatible model APIs. The model registry stores configurable endpoints and model
identifiers. Users can advance one stage at a time or enable
automatic progression within the task limits. The application sends
prepared requests to the selected endpoint and stores task records
locally. For development and testing,
a separate interface lets an operator relay a prepared request to an external
agent and import its response. The application records the declared
source of each imported response.
End-to-end support for locally hosted models is a goal for future development.

The backend parses stage responses, checks task-relative file paths,
and preserves stage deliveries and revision history. Delivery records
include hashes of the files written at each stage. The application
stores model requests with inventories that distinguish materials
supplied in full, supplied in part, listed by path, or marked unavailable.
Read records identify passages returned by file reads. For programs
that are run, execution records identify the program and interpreter,
the execution status, and the available outputs. These records
provide a basis for inspecting model-assisted assessments of prior
work, derivations, and the scope of manuscript claims.

Table~\ref{tab:stages} summarizes the implemented
functions and three development goals. Tool availability depends
on the stage, configuration, and remaining budget. The backend
retains previous deliveries when a stage is redone. After the
Final Report, it generates a separate factual summary of stage
deliveries, technical pauses, and available files.

\section{Empirical evaluation}
\label{sec:evaluation}

In each run, the user supplied a paper without
specifying a research question. All three runs delivered all 25
stages. The two November runs used the workflow definition
distributed with \AutoPhysicist{} version~\texttt{0.1.0} and
produced exploratory reports,
and the December run produced a theory manuscript.
We distinguish checks performed during each run from follow-up
calculations outside the workflow.

\subsection{Baryon-number susceptibilities}
\label{sec:evaluation-r42}

On 12 November 2026, the first run used
DeepSeek-V4.1-Flash through the DeepSeek API, with
\texttt{deepseek-flash} configured as the model identifier
for both authoring and review. The operator confirmed three retries, one after a
connection reset at stage~3 and two after insufficient-balance
responses at stage~12.

With the parameters of the Einstein--Maxwell--dilaton
model of Ref.~\cite{Chen:2025goz} held fixed, the run evaluated
the baryon-number susceptibility ratio at zero baryon chemical potential,
\begin{equation}
  R_{42}(T,0) = \frac{\chi_4^B(T,0)}{\chi_2^B(T,0)}.
\end{equation}
It compared a closed-form result with an estimate
from a cubic fit to the baryon density divided by the chemical
potential, \(\rho_B/\mu_B\), as a function of \(\mu_B^2\).
With a \(5\,\mathrm{MeV}\) step in \(\mu_B\), the maximum relative
difference across 12 temperatures was \(3.70\times10^{-9}\).

The run extracted comparison values from published
figures~\cite{Bazavov:2020R42,Li:2023HolographicCumulants}.
The prediction lay below the digitized lattice-QCD envelope at
seven of eight selected temperatures (140--171~MeV) and inside it
at 176~MeV. The run did not obtain numerical tables with the
required uncertainties. Computation Review also found that the
program applied the statistical rule only to synthetic test
cases. The report therefore retained the graphical comparison
and left statistical compatibility unresolved.

\subsection{Longitudinal quasinormal-mode benchmark}
\label{sec:evaluation-qnm}

The second run began on 13 November 2026 with a
study of vector mesons in a data-driven AdS/QCD
model~\cite{Chen:2026VectorMesons}. This run also used
DeepSeek-V4.1-Flash. The stage reports and manuscripts in
\texttt{DeepSeek\_B.zip} document the calculations and reviews
but do not establish the retry history. The Research Contract required reproduction of a longitudinal
quasinormal mode in the quadratic-dilaton model of
Mamani et al.~\cite{Mamani:2014VectorQNM} before proceeding to
dynamical predictions for the Fit-NN model of
Jiang et al.~\cite{Jiang:2026FitNN}.

At \((\pi T)^2/c=0.0708\) and \(q/\sqrt{c}=0.05\),
where \(c\) is the quadratic dilaton coefficient, two variants of
the same shooting method gave
\(\omega/\sqrt{c}=1.94742230-0.00723582i\) for the first
nonhydrodynamic longitudinal mode. Table~1 of
Ref.~\cite{Mamani:2014VectorQNM} gives \(1.94536-0.00365i\).
The relative differences were \(0.106\%\) for the real part and
\(98.24\%\) for the magnitude of the imaginary part. The latter
exceeded the \(0.5\%\) tolerance set for each component.
The run did not proceed to the planned Fit-NN dynamical calculations.
After the run, Chebyshev collocation and two-sided Frobenius
matching reproduced the computed frequency to the digits shown.
The discrepancy with the published value remains unresolved.

A separate error concerned the ultraviolet expansion
in Eq.~(C3) of Ref.~\cite{Jiang:2026FitNN}. The run interpreted a
residual in the differential equation as evidence that the published
expansion was incomplete at the stated order. Yet the \(z^4\log z\)
term computed at stage~18 lies within the stated \(O(z^3)\)
remainder and cancels the \(z^2\log z\) residual. None of the four
review stages corrected this inference. The Final Report repeated it.

\subsection{Charge cumulants in a lattice gas}
\label{sec:evaluation-gas}

On 13 December 2026, the third run started from
the same paper as the first~\cite{Chen:2025goz}, without importing
earlier stage results. It used a development build with the
planning prompts later released in version~\texttt{0.1.1}.

A single Codex subagent powered by GPT-6.3 Astra
served as the \emph{blind
author} and reviewed its own draft. A second agent acted as the
operator. It relayed the workflow requests and imported all 77
responses unchanged through the manual interface. The author
received the workflow inputs and tool outputs but no results from
the operator's separate checks. Automatic progression was disabled,
and \AutoPhysicist{} made no direct model API calls.

The source paper motivated a question about inferring
critical behavior from low-density information. In a two-species
Curie--Weiss lattice gas with shared sites, could an additive model
match the second, fourth, and sixth charge cumulants at zero field
while preserving the location of the critical point? The fits
combined a positive multiple of a fixed critical component with
a nonnegative mixture of independent Bernoulli pairs carrying
opposite unit charges.

At spectator activity \(B=0.065\), exact matches
existed, but every such fit underestimated the amplitude of the
singular term \(\lvert x-2.5\rvert^{4/3}\) in the bulk pressure by
more than \(42\%\), where \(x=\mu_B/T\). At \(B=0.20\), a fit to the two
lower orders was still possible, but no fit matched all three. For one fit at \(B=0.065\)
with core weight \(0.1\), Derivation Review found
\(\chi_8^{\mathrm{fit}}-\chi_8^{\mathrm{target}}\simeq-0.066873\).
This counterexample led the author to withdraw an earlier claim
of agreement at all orders before drafting the manuscript.

\subsection{Summary of the three cases}

Taken together, the three cases illustrate how the workflow can
help researchers check calculations and explore new questions.
In the first run, two evaluations of \(R_{42}\) agreed closely,
although the prediction lay below the digitized lattice-QCD
envelope at most of the temperatures compared. In the second,
a benchmark test exposed a discrepancy in the damping rate.
Two follow-up calculations outside the workflow supported the
frequency obtained in the run. The third run started from the same
paper as the first and explored a different question in a lattice
gas. It showed that even when a fit reproduces three low-order
cumulants and the location of the critical point, it can still
substantially underestimate the critical amplitude.

\section{Limitations and future evaluation}
\label{sec:limitations}

Agreement between different calculations provides a useful
consistency check, although shared assumptions, formulas, or
numerical procedures may introduce common systematic errors.
Some additional checks in the case studies were performed
outside the workflow. Independent verification of the retained
scientific claims and assessment of their novelty remain necessary.

All three runs began with papers coauthored by the present
authors. The first and third runs explored different questions
from the same source, but both the planning prompts and the
authoring setup changed. These cases cannot isolate the effect
of the prompt revision. The first run required operator-confirmed retries,
and the third relied on an operator at every request. These cases
do not establish the reliability of unattended operation.

Future evaluations should use unfamiliar papers and different
model configurations, including cases with missing data or
unstable computations. For each run, we would record whether it
finished, how often an operator intervened, which planned checks
were completed, and whether the final draft narrowed its claims
when a decisive check was missing or inconclusive. The Research
Contract and the corresponding source, execution, and review
records would support this assessment~\cite{frontierphysics,physclosurebench}.
ResearchWorld illustrates how branching from shared
checkpoints can help assess how changes to individual agent roles
affect downstream research outputs~\cite{wu2026researchworld}.

Given the scope and API budget of the current prototype, we leave three extensions for future work. First, Closed-Loop Refinement would use calculation results and review feedback to revisit hypotheses, research plans, and manuscript claims. Comparisons under matched tasks and budgets could test whether additional refinement cycles improve subsequent research decisions. Second, we plan to extend the current model-assisted review by assigning distinct roles to referee, verifier, execution, and editor/coordinator agents alongside the author agent. Explicit handoffs would allow these agents to track which tools were used, which checks were performed, and which claims still require support. Third, we plan to evaluate locally hosted models across the full workflow, including tool use, drafting, and review. Local hosting could reduce reliance on external APIs and support privacy-sensitive deployments. Offline operation would depend on the local availability of the required inputs and tools.

\section{Conclusion}
\label{sec:conclusion}

We have presented \AutoPhysicist{}, an evidence-guided agentic
workflow for theoretical physics. Starting from a research paper,
the workflow supports the exploration of research directions,
the formulation of research questions, analytical derivations,
numerical calculations, and manuscript preparation and review.
A central feature of its design is the explicit connection between
the proposed scientific contribution, the evidence required to
assess it, and the conclusions retained in the manuscript.
Once a question is chosen, the Research Contract specifies the
evidence required. Evidence Synthesis compares these requirements
with the results obtained, and the Final Report lists the checks
that remain open.

The three proof-of-concept runs, based on two papers in
holographic QCD, illustrate the potential of this approach.
The workflow explored different research questions, performed
analytical and numerical investigations, and produced two
exploratory reports and a theory manuscript that reflect
different levels of scientific support. In particular, the first
and third runs show how the same source paper can motivate
distinct investigations, here a susceptibility ratio in a
holographic model and charge cumulants in a lattice gas.

The case studies also highlight the value of preserving
intermediate research records. These records make it possible
to examine why a comparison with lattice QCD remained
statistically inconclusive, why a planned investigation was
discontinued after a failed benchmark, where an incorrect
inference survived model-assisted review, and how a higher-order
check led to the withdrawal of a claim. Although all three runs
delivered all 25 stages, completing the workflow does not by
itself establish their scientific conclusions, which still
require independent assessment of the underlying assumptions,
derivations, and numerical evidence.

More broadly, \AutoPhysicist{} provides a framework for exploring
how AI agents can assist theoretical physicists throughout the
research process while keeping the reasoning and evidence behind
scientific claims accessible for critical examination. We believe
that combining research exploration with explicit evidence
requirements and traceable intermediate results is a promising
direction for the development of AI-assisted scientific research.

\section{Data and code availability}
\label{sec:availability}

The source code of \AutoPhysicist{} is available at
\url{https://github.com/XunChenhep/AutoPhysicist-T}
under the GNU General Public License, version~3 or later.
The Zenodo archive contains release~\texttt{0.1.1} and
the reports from the three case studies under
DOI~\href{https://doi.org/10.5281/zenodo.25173272}{\mbox{\texttt{10.5281/zenodo.25173272}}}.
The software package includes installation scripts
and dependency specifications. Both November runs predate this
release. The files \texttt{DeepSeek\_A.zip},
\texttt{DeepSeek\_B.zip}, and \texttt{ChatGPT\_A.zip} contain
the stage reports and manuscript PDFs for
Secs.~\ref{sec:evaluation-r42}, \ref{sec:evaluation-qnm},
and~\ref{sec:evaluation-gas}, respectively. The case archives
do not include per-request logs or the full set of programs
and numerical inputs needed to reproduce the calculations.

\begin{acknowledgments}
This work is supported in part by the National Natural Science Foundation of China (NSFC) under Grant No.~12405154.
Assistance on many details was provided by Claude Opus 5.5 and ChatGPT 6.2~Sol.
\end{acknowledgments}

\bibliography{autophysicist_refs}
\end{document}